\documentclass[11pt,a4paper]{article}

\usepackage[T1]{fontenc}
\usepackage[utf8]{inputenc}
\usepackage{graphicx}
\usepackage{amsmath,amssymb}
\usepackage{cite}
\usepackage[colorlinks=true,linkcolor=blue,citecolor=blue,urlcolor=blue]{hyperref}
\usepackage{orcidlink}
\usepackage{QCDEX2026}

\begin{document}

\noindent\includegraphics[width=0.4\textwidth]{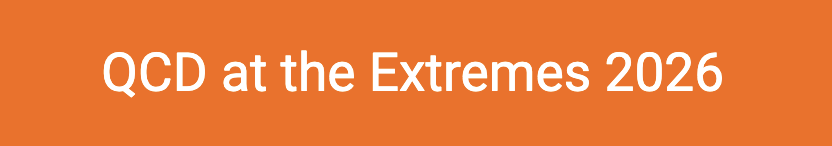}\par
\vspace{0.6em}
\begin{center}
  {\LARGE\bfseries Chiral and deconfinement crossovers in higher order baryon fluctuations\par}
  \vspace{0.8em}
  {\large
    Dhananjay Singh$^{1,*}$\orcidlink{0009-0005-7289-1775}
    \quad and\quad Arvind Kumar$^{1}$\orcidlink{0000-0003-1873-6094}\par}
  \vspace{0.5em}
  {\small
    $^{1}$Department of Physics, Dr. B. R. Ambedkar National Institute of Technology Jalandhar, Jalandhar 144008, India\par}
  \vspace{0.35em}
  {\small $^{*}$Corresponding author: \href{mailto:snaks16aug@gmail.com}{snaks16aug@gmail.com}\par}
  \vspace{0.35em}
  {\small\itshape refereed by the conveners of QCDEX2026\par}
\end{center}
\vspace{0.5em}

\begin{abstract}
Lattice QCD at zero baryon chemical potential finds that the deconfinement crossover lies only a few MeV below the chiral crossover. The higher order baryon susceptibilities are derivatives of the pressure. Each crossover can give a peak or a change of sign in these derivatives. We compute these susceptibilities within the Polyakov chiral SU(3) quark mean field model with and without the fermion vacuum term. At zero baryon chemical potential, the deconfinement crossover in the model lies 26.1 MeV below the chiral crossover with the vacuum term and 19.8 MeV without it. The fourth order baryon susceptibility $\chi_4^B$ shows two maxima, one near each crossover. Its second maximum disappears when a change of the Polyakov loop potential reduces the gap between the two crossovers to 16 MeV or less. On the lattice, the gap is only a few MeV. This may be too small to give a second maximum. At finite baryon chemical potential up to $\mu_B = 500$ MeV, the ratio of $\chi_4^B$ to the second order baryon susceptibility $\chi_2^B$ changes sign along the chiral crossover line only when the vacuum term is included. The heavy-ion conditions of strangeness neutrality and a fixed electric charge to baryon density ratio move this sign change further along the line.
\end{abstract}

\noindent\textbf{Keywords:} QCD phase diagram; chiral crossover; deconfinement; baryon number fluctuations; fermion vacuum term

\section{Introduction}
\label{sec:intro}
Heating hadronic matter into the quark gluon plasma frees quarks and gluons from confinement and restores chiral symmetry \cite{Borsanyi2025}. At zero baryon chemical potential, lattice QCD with physical quark masses shows that the transition is an analytic crossover and not a true phase transition \cite{Aoki2006}. The deconfinement crossover temperature obtained from the static quark free energy is found to lie a few MeV below the chiral one in the infinite volume limit \cite{Borsanyi2025}. Lattice QCD places the chiral crossover at $T_{pc} = 158.0 \pm 0.6$ MeV \cite{Borsanyi2020}. In the same work, the chiral crossover line is extrapolated up to $\mu_B \approx 300$ MeV under strangeness neutrality. Chiral model calculations and O(4) scaling functions show that the ratios of the sixth and eighth order net baryon cumulants to the second order one change rapidly in the transition region \cite{Friman2011}. The sixth order cumulant is also expected to change sign in this region at physical quark masses. On the experimental side, the STAR collaboration has measured cumulants of the net proton number distribution up to fourth order in phase II of the Beam Energy Scan program \cite{STAR2025}. These measurements cover Au+Au collisions at $\sqrt{s_{NN}} = 7.7$ to 27 GeV. These studies suggest that the higher order baryon susceptibilities are sensitive to the transition region. This raises the question of whether the deconfinement and chiral crossovers can leave separate features in these susceptibilities.

Motivated by this, we compute the higher order baryon susceptibilities within the Polyakov chiral SU(3) quark mean field (PCQMF) model \cite{Wang2001,Kumari2021} with and without the fermion vacuum term \cite{Singh2025}. This term changes the fluctuations of the net baryon number near the chiral crossover in the Polyakov quark meson model \cite{Skokov2010}. The present work is based on Ref. \cite{Singh2026}, which reports the diagonal and off-diagonal susceptibilities of all three conserved charges. Here we focus on two results from that paper. One is a double peak in the fourth order baryon susceptibility at zero baryon chemical potential. The other is a sign change of the ratio of the fourth order to the second order baryon susceptibility $\chi_4^B/\chi_2^B$ along the chiral crossover line when the vacuum term is included. The article is organized as follows. In Sec. \ref{sec:model}, we briefly introduce the model and the susceptibilities of the conserved charges. The two results are discussed in Sec. \ref{sec:results}, and Sec. \ref{sec:summary} gives a summary.

\section{Formalism and methods}
\label{sec:model}
In the PCQMF model, constituent quarks couple to scalar and vector meson fields \cite{Wang2001,Kumari2021}. The scalar fields $\sigma$ and $\zeta$ act as order parameters for chiral symmetry breaking in the nonstrange and strange sectors. A dilaton field $\chi$ accounts for the broken scale invariance of QCD, and the Polyakov loop $\Phi$ serves as an order parameter for deconfinement. In the mean field approximation, the thermodynamic potential is the sum of four terms,
\begin{equation}
  \Omega = \Omega_{\rm mes} + \Omega^{\rm vac}_{\bar q q} + \Omega^{\rm th}_{\bar q q} + \mathcal{U}(\Phi,\bar\Phi;T).
  \label{eq:omega}
\end{equation}
The mesonic part $\Omega_{\rm mes}$ follows from the chiral SU(3) Lagrangian \cite{Papazoglou1998} in its quark mean field form \cite{Wang2001}. The quarks enter through their constituent masses $m_i^* = -g_\sigma^i\sigma - g_\zeta^i\zeta - g_\delta^i\delta + m_{i0}$, where $\delta$ is the isovector scalar field. Only the strange quark has a bare mass $m_{s0} = 29$ MeV. The fermion vacuum term is the zero temperature quark loop, and dimensional regularization gives \cite{Skokov2010}
\begin{equation}
  \Omega^{\rm vac}_{\bar q q} = -\frac{N_c}{8\pi^2} \sum_{i=u,d,s} m_i^{*4} \ln\frac{m_i^*}{\Lambda},
  \label{eq:vac}
\end{equation}
with $N_c = 3$ and the regularization scale $\Lambda = 600$ MeV \cite{Singh2025}. For the calculation without the vacuum term, we refit the mesonic parameters to the same vacuum observables.

The quark chemical potentials are given by $\mu_i = B_i\mu_B + Q_i\mu_Q + S_i\mu_S$, where $(B_i, Q_i, S_i)$ are the quantum numbers of flavor $i$. Coupling to the vector mean fields shifts them to
\begin{equation}
  \mu_i^* = \mu_i - g_\omega^i\,\omega - g_\rho^i\,\rho - g_\phi^i\,\phi.
  \label{eq:mustar}
\end{equation}
Here $\omega$ and $\rho$ couple to the $u$ and $d$ quarks, and $\phi$ couples to the $s$ quark. All vector couplings are set to zero in this work, so that $\mu_i^* = \mu_i$. The thermal quark term reads
\begin{equation}
  \Omega^{\rm th}_{\bar q q} = -\sum_{i=u,d,s} \frac{\gamma_i T}{(2\pi)^3} \int_0^\infty d^3k \left\{ \ln \mathcal{N}_i^- + \ln \mathcal{N}_i^+ \right\},
  \label{eq:th}
\end{equation}
with the spin degeneracy $\gamma_i = 2$. Here $\mathcal{N}_i^- = 1 + e^{-3E_-} + 3\Phi e^{-E_-} + 3\bar\Phi e^{-2E_-}$ and $\mathcal{N}_i^+ = 1 + e^{-3E_+} + 3\bar\Phi e^{-E_+} + 3\Phi e^{-2E_+}$, with $E_\pm = (E_i^*(k) \pm \mu_i^*)/T$ and $E_i^*(k) = \sqrt{k^2 + m_i^{*2}}$. For the Polyakov loop potential, we use the logarithmic form \cite{Rossner2007}. We include the backreaction of the quarks on this potential by the mapping of Ref. \cite{Haas2013}. In this mapping, the coefficients of $\mathcal{U}$ are evaluated at a Yang-Mills temperature $T_{\rm YM}$ given by
\begin{equation}
  \frac{T_{\rm YM} - T_0^{\rm YM}}{T_0^{\rm YM}} = 0.57\, \frac{T_{\rm glue} - T_0^{\rm glue}}{T_0^{\rm glue}},
  \label{eq:tym}
\end{equation}
where the glue temperature is $T_{\rm glue} = T$ and $T_0^{\rm YM} = T_0^{\rm glue} = T_0 = 200$ MeV. This mapping separates the chiral and deconfinement crossovers both with and without the vacuum term \cite{Singh2026}. At each $T$ and $\mu_B$, we solve the gap equations $\partial\Omega/\partial\varphi_a = 0$ for every mean field $\varphi_a$.

The susceptibilities of the conserved charges are derivatives of the scaled pressure $p/T^4$ with respect to $\hat\mu_X \equiv \mu_X/T$, the chemical potentials in units of the temperature,
\begin{equation}
  \chi^{BQS}_{ijk} = \frac{\partial^{\,i+j+k} (p/T^4)}{\partial \hat\mu_B^i\, \partial \hat\mu_Q^j\, \partial \hat\mu_S^k},
  \label{eq:chi}
\end{equation}
with $p = -\Omega$. We compute the derivatives by automatic differentiation in JAX \cite{JAX} at each point in the $(T,\mu_B)$ plane, so no Taylor expansion in $\mu_B$ is involved. Each crossover is located from its own order parameter. We use the subtracted chiral condensate $\Delta_{l,s} = (\sigma - r\zeta)/(\sigma_0 - r\zeta_0)$ as the chiral order parameter, where $r = h_x/h_y$ is the ratio of the explicit symmetry breaking parameters. The chiral crossover temperature $T_{pc}$ is the temperature at which $-d\Delta_{l,s}/dT$ peaks. Similarly, the deconfinement crossover temperature $T_{dec}$ is the temperature at which $d\Phi/dT$ peaks. The parameter sets with and without the vacuum term are listed in Ref. \cite{Singh2026}.

\section{Results}
\label{sec:results}
In this section we present the results with and without the fermion vacuum term. We first locate the two crossovers in Sec. \ref{sec:twocross}. In Sec. \ref{sec:chi4}, we test whether the gap between them controls the two maxima of the fourth order baryon susceptibility at zero baryon chemical potential. The ratio $R_{42}^B \equiv \chi_4^B/\chi_2^B$ is then computed in Sec. \ref{sec:r42} along the chiral crossover line that starts at $T_{pc}$.

\subsection{Two crossovers at zero baryon chemical potential}
\label{sec:twocross}
\begin{figure}[!htb]
  \centering
  \includegraphics[width=0.8\textwidth]{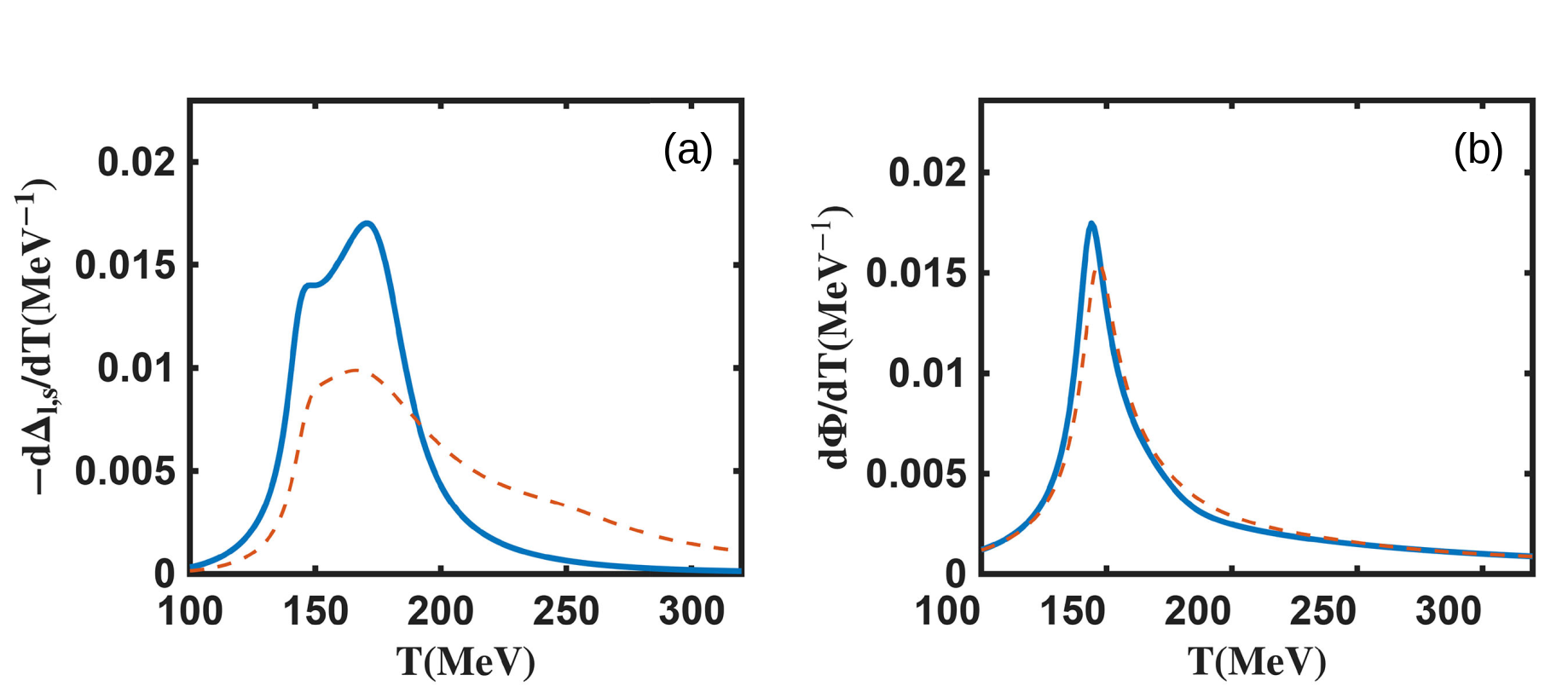}
  \caption{Temperature derivatives (a) $-d\Delta_{l,s}/dT$ of the subtracted chiral condensate and (b) $d\Phi/dT$ of the Polyakov loop at $\mu_B = 0$. Solid (dashed) lines correspond to PCQMF with (without) the fermion vacuum term. Adapted from Fig. 3(b) and (c) of Ref. \cite{Singh2026}.}
  \label{fig:cross}
\end{figure}

In Fig. \ref{fig:cross}, we plot the temperature derivatives of the subtracted chiral condensate and the Polyakov loop with and without the fermion vacuum term. With the vacuum term we find $T_{pc} = 170.5$ MeV and $T_{dec} = 144.4$ MeV, which puts the deconfinement crossover 26.1 MeV below the chiral one. Without the vacuum term the two temperatures are 166.4 MeV and 146.6 MeV, and the gap is 19.8 MeV. The solid curve of $-d\Delta_{l,s}/dT$ passes through an inflection near $T_{dec}$ before it reaches the chiral peak at $T_{pc}$. The dashed curve rises straight to its chiral peak without an inflection. Both values of $T_{pc}$ lie above the lattice value of 158 MeV \cite{Borsanyi2020}. This offset changes with the parameter set \cite{Singh2026}. The ordering of the two crossovers agrees with the lattice \cite{Borsanyi2025} and with functional QCD. In Ref. \cite{Lu2026}, the chiral crossover lies at 157 MeV and the deconfinement crossover at 152 MeV. The gap in the model is much larger than what is found in both approaches.

\subsection{Double peak in the fourth order baryon susceptibility}
\label{sec:chi4}
\begin{figure}[!htb]
  \centering
  \includegraphics[width=0.42\textwidth]{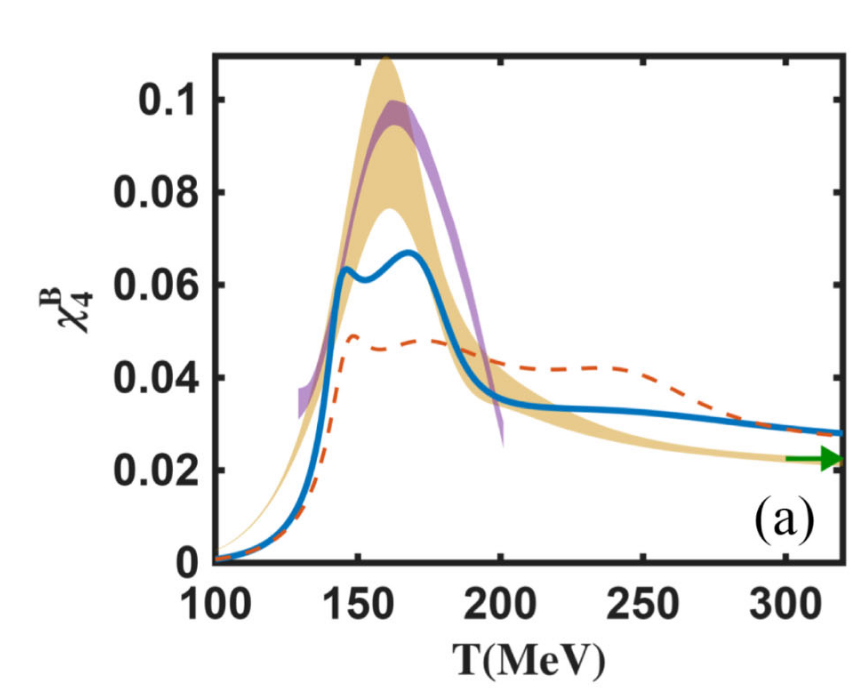}
  \caption{Fourth order baryon susceptibility $\chi_4^B$ at $\mu_B = 0$. Solid (dashed) lines correspond to PCQMF with (without) the fermion vacuum term. The purple band is built from the continuum results of Ref. \cite{Borsanyi2024}, and the amber band is the continuum estimate of Ref. \cite{Abuali2025}. The arrow marks the Stefan-Boltzmann limit $2/(9\pi^2)$. Adapted from Fig. 6(a) of Ref. \cite{Singh2026}.}
  \label{fig:chi4}
\end{figure}

The fourth order baryon susceptibility $\chi_4^B$ at zero baryon chemical potential is plotted in Fig. \ref{fig:chi4}. This susceptibility has two maxima between $T = 125$ and 200 MeV, one near $T_{dec}$ and one near $T_{pc}$. The continuum lattice results show only a single peak in the same temperature range \cite{Abuali2025}. To test whether the second maximum in $\chi_4^B$ comes from the large gap between the two crossovers, we change the Polyakov loop potential. We use $T_0 = 182$ and 270 MeV and also replace the logarithmic potential by a polynomial form \cite{Singh2026}. The resulting values are listed in Table \ref{tab:delta}. The second maximum appears in every set with a gap of 19.8 MeV or more and is absent in every set with a gap of 16 MeV or less. However, the variations that remove the second maximum move other results away from the lattice. Setting $T_0$ to 270 MeV raises $T_{pc}$ to 182.6 MeV, and the polynomial potential leaves no minimum of the squared speed of sound above $T = 100$ MeV \cite{Singh2026}. The lattice finds this minimum at $T \approx 145$ to 150 MeV \cite{Bazavov2014}. We therefore keep the logarithmic potential with $T_0 = 200$ MeV. The values in Table \ref{tab:delta} suggest that each crossover gives its own maximum in $\chi_4^B$ when the gap is large enough. The lattice gap of a few MeV \cite{Borsanyi2025} may then be too small to give a second maximum.

\begin{table}[!htb]
  \centering
  \caption{Chiral crossover temperature $T_{pc}$ and gap $\Delta = T_{pc} - T_{dec}$ for different Polyakov loop potentials at $\mu_B = 0$, with the number of $\chi_4^B$ maxima over $T = 125$ to 200 MeV. All temperatures are in MeV. Values from Ref. \cite{Singh2026}.}
  \label{tab:delta}
  \vspace{4pt}
  \renewcommand{\arraystretch}{1.15}
  \begin{tabular}{llccc}
    \hline
    Polyakov loop potential & Vacuum term & $T_{pc}$ & $\Delta$ & $\chi_4^B$ maxima \\
    \hline
    Logarithmic, $T_0 = 182$ & yes & 167.5 & 31.9 & 2 \\
    Logarithmic, $T_0 = 200$ & yes & 170.5 & 26.1 & 2 \\
    Polynomial, $T_0 = 200$ & yes & 165.6 & 16.0 & 1 \\
    Logarithmic, $T_0 = 270$ & yes & 182.6 & 8.2 & 1 \\
    \hline
    Logarithmic, $T_0 = 182$ & no & 164.6 & 27.0 & 2 \\
    Logarithmic, $T_0 = 200$ & no & 166.4 & 19.8 & 2 \\
    Polynomial, $T_0 = 200$ & no & 166.4 & 13.8 & 1 \\
    Logarithmic, $T_0 = 270$ & no & 182.6 & 3.9 & 1 \\
    \hline
  \end{tabular}
\end{table}

\begin{figure}[!htb]
  \centering
  \includegraphics[width=0.48\textwidth]{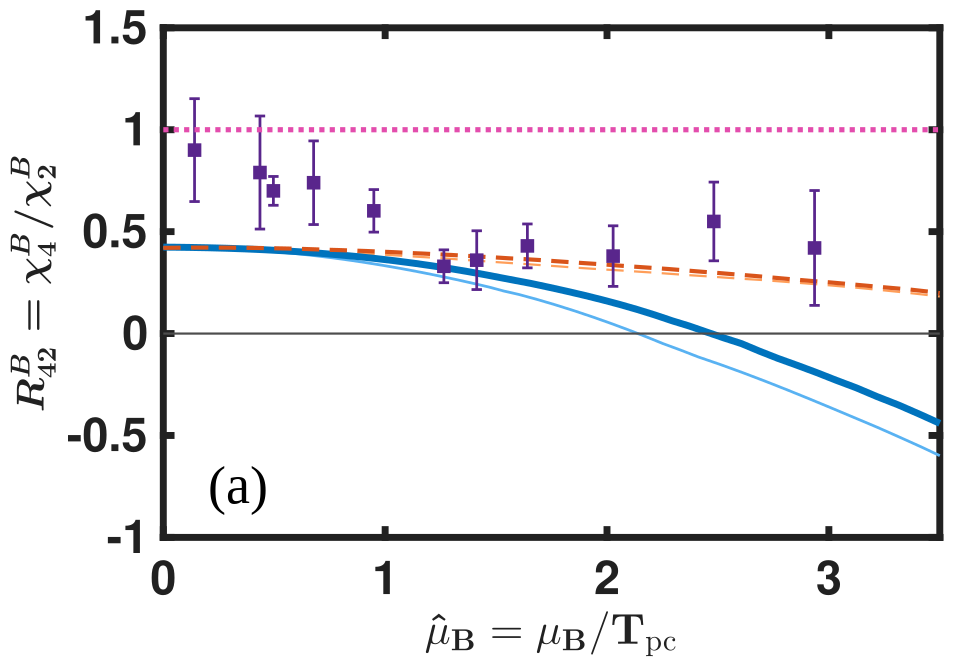}\hfill
  \includegraphics[width=0.48\textwidth]{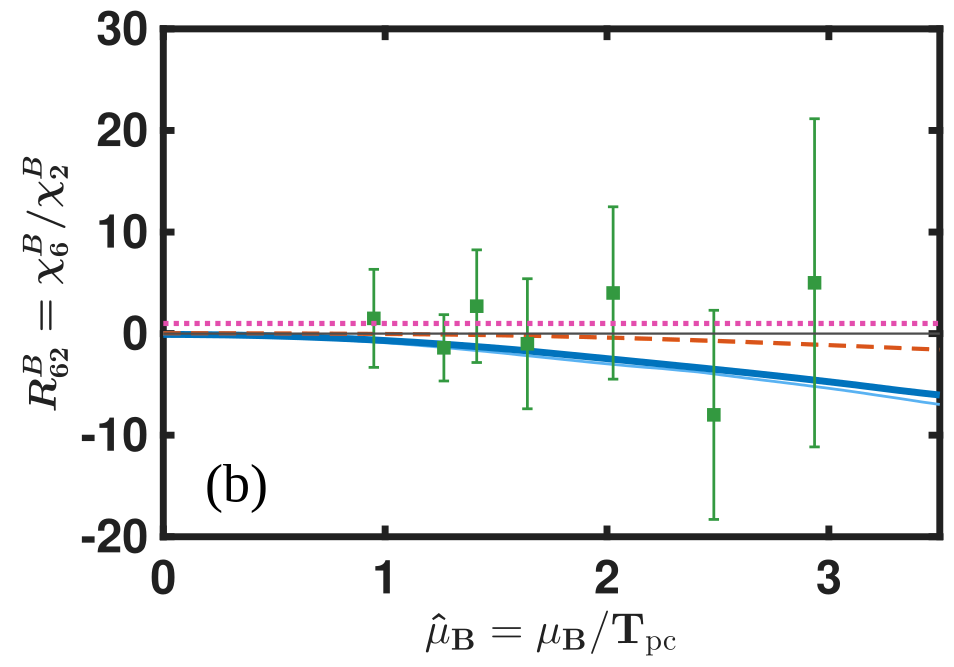}\\[2pt]
  \includegraphics[width=0.9\textwidth]{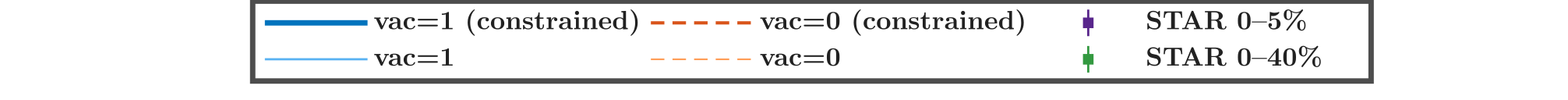}
  \caption{Cumulant ratios (a) $R_{42}^B = \chi_4^B/\chi_2^B$ and (b) $R_{62}^B = \chi_6^B/\chi_2^B$ along the chiral crossover line as functions of $\hat\mu_B = \mu_B/T_{pc}$. Thick curves impose strangeness neutrality and a fixed electric charge to baryon density ratio $n_Q/n_B = 0.4$. Thin curves set $\mu_Q = \mu_S = 0$. Solid (dashed) lines correspond to PCQMF with (without) the fermion vacuum term, labelled vac = 1 (vac = 0) in the legend. Squares are STAR net proton data for 0 to 5\% centrality in (a) \cite{STAR2025,Adam2021} and 0 to 40\% centrality in (b) \cite{STAR2026}. The dotted line marks the hadron resonance gas value of unity. Adapted from Fig. 14(b) and (d) of Ref. \cite{Singh2026}.}
  \label{fig:r42}
\end{figure}

\subsection{Sign change of the kurtosis ratio along the crossover line}
\label{sec:r42}
We now turn to finite baryon chemical potential. In Fig. \ref{fig:r42}, we plot the kurtosis ratio $R_{42}^B$ and the ratio $R_{62}^B \equiv \chi_6^B/\chi_2^B$ of the sixth to the second order baryon susceptibility. Both ratios are evaluated along the chiral crossover line up to $\mu_B = 500$ MeV and shown as functions of $\hat\mu_B = \mu_B/T_{pc}$. The ratio $R_{42}^B$ with the vacuum term decreases monotonically from about 0.42 at $\hat\mu_B = 0$ and crosses zero at $\hat\mu_B \approx 2.15$ for vanishing electric charge and strangeness chemical potentials $\mu_Q = \mu_S = 0$. This sign change comes from $\chi_4^B$, since $\chi_2^B$ stays positive throughout the range of $\hat\mu_B$ \cite{Singh2026}. The ratio without the vacuum term also starts at about 0.42 and decreases, but it never changes sign. To compare with the STAR data, we impose the heavy-ion conditions of strangeness neutrality $n_S = 0$ and a fixed electric charge to baryon density ratio $n_Q/n_B = 0.4$ \cite{Singh2026}. Here $n_X = \partial p/\partial\mu_X$ is the net density of the conserved charge $X = B, Q, S$. We solve these two conditions together with the gap equations for $\mu_Q$ and $\mu_S$, and we take the derivatives of Eq. (\ref{eq:chi}) at these fixed values. We locate the chiral crossover line again for this constrained system. The zero crossing of $R_{42}^B$ with the vacuum term then moves to $\hat\mu_B \approx 2.47$, while the ratio without the vacuum term stays positive.

The STAR central values for the net proton number \cite{STAR2025,Adam2021} are larger than both model curves at small $\hat\mu_B$ and stay positive over the whole range. For $R_{62}^B$, the curves with the vacuum term start negative and become more negative as $\hat\mu_B$ grows. The STAR error bars at sixth order are large \cite{STAR2026}, and all model curves fall within them. We should point out here that the model ratios are evaluated on the chiral crossover line, while the STAR points lie on the chemical freeze-out line.

\section{Summary and outlook}
\label{sec:summary}
We have computed the higher order baryon susceptibilities within the PCQMF model with and without the fermion vacuum term. The gap between the deconfinement and chiral crossovers at zero baryon chemical potential is 26.1 MeV with the vacuum term and 19.8 MeV without it. The fourth order baryon susceptibility $\chi_4^B$ resolves this gap as two maxima. Over all the Polyakov loop potentials we tried, the second maximum appears only when the gap is 19.8 MeV or more. The gap of a few MeV found on the lattice may therefore be too small to give a second maximum. Furthermore, the ratio $R_{42}^B$ changes sign along the chiral crossover line below $\mu_B = 500$ MeV only when the vacuum term is included. The zero crossing lies at $\hat\mu_B \approx 2.15$ for $\mu_Q = \mu_S = 0$ and moves to about 2.47 under the conditions of heavy-ion collisions. A treatment of the meson fluctuations beyond the mean field and the search for a critical end point with and without the vacuum term are left for future work.

\section*{Acknowledgements}
D. S. sincerely acknowledges the support for this work from the Ministry of Education (MoE), Government of India, through an Institute fellowship at the National Institute of Technology Jalandhar. A. K. sincerely acknowledges the Anusandhan National Research Foundation (ANRF), Government of India, for funding the research project under the Science and Engineering Research Board-Core Research Grant (SERB-CRG) scheme (File No. CRG/2023/000557). The authors gratefully acknowledge the High Performance Computing (HPC) facility provided by Dr. B. R. Ambedkar National Institute of Technology Jalandhar (NIT Jalandhar) for supporting the computational requirements of this research work.

\bibliographystyle{QCDEX2026}
\bibliography{QCDEX2026}

\end{document}